\documentclass[journal,onecolumn]{IEEEtran}

\ifCLASSINFOpdf
\else
\fi

\usepackage{graphicx}
\usepackage{microtype}
\usepackage{xcolor}
\usepackage{placeins}
\usepackage{rotating}
\usepackage{url}
\usepackage{multirow}
\usepackage{stmaryrd}
\usepackage{hyperref}
\usepackage{lineno}
\usepackage{setspace}
\usepackage{algcompatible}
\usepackage{amsmath,amssymb,amsfonts}
\usepackage{mathtools}
\usepackage{booktabs}
\usepackage{tabularx}
\usepackage{array}
\usepackage{float}
\usepackage{braket}
\usepackage[noadjust]{cite}
\usepackage{epstopdf}
\usepackage{footnote}
\usepackage{adjustbox}
\usepackage{hyphenat}
\usepackage[english]{babel}
\usepackage{pgfplots}
\pgfplotsset{compat=1.18}
\usepackage{threeparttable}
\usepackage[justification=centering]{caption}
\makesavenoteenv{tabular}
\usepackage{tikz}
\usetikzlibrary{positioning,arrows.meta}

\usepackage{tikz}
\usetikzlibrary{positioning,arrows.meta,fit}

\usepackage{amsthm}

\begin{document}

\title{Noise-Aware Simulation and Finite-Check Analysis of
Local-Operations Quantum Secret Sharing}

\author{Kartick Sutradhar
\IEEEcompsocitemizethanks{%
\IEEEcompsocthanksitem
Kartick Sutradhar with the Department of Computer
Science and Engineering, Indian Institute of Information Technology Sri City,
Chittoor, India.
E-mail: \texttt{kartick.sutradhar@gmail.com}.
}%
}

\maketitle
\begin{abstract}
Quantum secret sharing (QSS) distributes a secret among spatially separated
participants so that only an authorized coalition can reconstruct it. Local
operations and classical communication (LOCC) provide an attractive recovery
model because participants need not perform a joint quantum operation. This
paper presents a reproducible simulation-based performance study of the
standard $(2,n)$ LOCC-QSS construction based on orthogonal multipartite
$d$-qudit states. The study is motivated by the local distinguishability and
security framework of Yang \emph{et al.} and does not claim a new quantum
sharing primitive. We formulate a transparent stochastic channel model in
which each transmitted qudit is independently replaced by a maximally mixed
state with probability $p$. This yields a closed-form check-error probability
and a finite-sample probability of falsely aborting an honest session. We
compare these quantities with a deliberately simplified intercept--measure--
resend benchmark in which a disturbed check outcome is uniformly randomized.
Monte Carlo experiments use $200\,000$ trials per parameter point, prime
dimensions $d\in\{3,5,7,11\}$, $n=d$ participants/qudits, and four channel
noise levels. The results show the expected trade-off: increasing the number
of check rounds improves detection of the benchmark attack but also increases
the probability of an honest abort under channel noise. We report analytic
values alongside simulation estimates, standard errors, assumptions, and
limitations so that the numerical results are auditable. The paper provides
a baseline for subsequent density-matrix and device-level studies of LOCC-QSS.
\end{abstract}

oindent\textbf{Keywords:} 
Quantum secret sharing, local operations and classical communication,
LOCC, qudit, multipartite entanglement, intercept--resend, Monte Carlo
simulation, quantum communication noise.
\par\medskip

\section{Introduction}
Quantum secret sharing is a cryptographic primitive in which a dealer
distributes information among a set of participants and imposes an access
structure on reconstruction. In a $(k,n)$ threshold scheme, every coalition
of at least $k$ participants is authorized, whereas coalitions smaller than
$k$ should not recover the secret. The foundational QSS proposals established
the connection between multipartite entanglement and distributed
reconstruction \cite{Hillery1999,Cleve1999,Gottesman2000}. Later work
considered communication efficiency, generalized secret sharing, and
different entanglement resources \cite{Karlsson1999,Xiao2004,Singh2005,Fortescue2012}. An important design direction is to restrict the recovery stage to local
quantum operations supplemented by classical communication. In an LOCC-QSS
scheme, separated participants measure their own subsystems and exchange
classical outcomes rather than applying a joint quantum operation. Rahaman
and Parker developed a QSS construction based on local distinguishability
\cite{Rahaman2015}. Yang \emph{et al.} subsequently studied orthogonal
multipartite entangled states in $d$-qudit systems and presented a standard
$(2,n)$-threshold construction, together with an analysis of information
leakage in ramp schemes and a near-perfect $(3,4)$ construction
\cite{Yang2015}. 
The practical performance of such a protocol depends on more than ideal
state distinguishability. A finite number of test rounds produces statistical
uncertainty \cite{krishnaiah2024metadata,sutradhar2024blockchain,sutradhar2024aggregation,sutradhar2024aggregationphysica,sutradhar2025threshold,sutradhar2025sqdapms,sutradhar2025efficient,challagundla2024qvanet,challagundla2024authentication,bantupalli2025qkd,bantupalli2025openmp,bantupalli2026qsvcom,bantupalli2026observability,venkatesh2023privacy,venkatesh2024electronic,venkatesh2024lightweight,venkatesh2024healthcare}. Physical noise can also produce mismatches in the correlations
used for eavesdropping checks. If the dealer aborts whenever at least one
test fails, adding more tests increases attack sensitivity but can also
increase false alarms. A useful engineering evaluation should therefore
report both detection and false-abort probabilities under an explicit
noise model \cite{Tavakoli2015,Shamir1979,WoottersFields1989,NielsenChuang,sutradhar2020efficient,sutradhar2020generalized,sutradhar2020hybrid,sutradhar2021simulation,sutradhar2021enhanced,sutradhar2021secret,sutradhar2021cost,sutradhar2021qss,sutradhar2021sorting,sutradhar2022comparison,sutradhar2023vehicular,sutradhar2023aggregation,sutradhar2023q-iot,sutradhar2024survey,sutradhar2024svqcp,sutradhar2024smart,sutradhar2024metaverse}.

This paper provides such an evaluation. Its contribution is a reproducible
finite-check model and Monte Carlo baseline for the standard $(2,n)$
LOCC-QSS setting. The model is intentionally modest: it does not simulate
the full quantum circuit, photon source, detector, or adversarial quantum
channel. Instead, it maps an explicitly stated qudit replacement channel to
the check-outcome statistics and validates the resulting formula by
sampling. The results are useful for parameter screening and for identifying
the assumptions that a more complete physical simulation must replace. The main contributions are:
\begin{itemize}
\item A finite-check stochastic model for honest-channel mismatch and
      session-abort probability under independent qudit replacement noise.
\item A clearly delimited intercept--measure--resend benchmark for
      illustrating how check-round count affects detection probability.
\item Monte Carlo validation across four prime dimensions and four channel
      noise levels, with analytic baselines and standard errors.
\item A discussion of the limits of the simplified model and a roadmap
      toward density-matrix, coherent-attack, and hardware-aware evaluation.
\end{itemize}

\section{Background and Protocol Setting}
\subsection{Threshold access structure}
Let Alice be the dealer and let $B_1,\ldots,B_n$ denote the participants.
A $(2,n)$ threshold access structure requires any two or more participants
to recover the classical secret, while a single participant should not
obtain information from their subsystem alone. In the construction studied
by Yang \emph{et al.}, the dealer chooses between two orthogonal
multipartite entangled states. In the notation of that work, the two states
for a $d$-qudit system can be written as
\begin{align}
|\psi_1\rangle &=
\frac{1}{\sqrt d}\sum_{j=0}^{d-1}|j,j,\ldots,j\rangle, \label{eq:psi1}\\
|\psi_2\rangle &=
\frac{1}{\sqrt d}\sum_{j=0}^{d-1}
|j,j+1,\ldots,j+d-1\rangle, \label{eq:psi2}
\end{align}
where additions are modulo $d$. The source construction uses prime
dimension for the stabilizer-based uniqueness argument and takes the
number of subsystems to match the dimension in the state construction.

For either state, the reduced density operator of an individual subsystem
is maximally mixed:
\begin{equation}
\rho_{B_i}=\operatorname{Tr}_{\overline{B_i}}
(|\psi_a\rangle\langle\psi_a|)=\frac{I_d}{d}.
\label{eq:reduced}
\end{equation}
Consequently, an isolated participant cannot distinguish the two encoded
states from their local subsystem. Two or more cooperating participants
can use local computational-basis measurements and classical comparison
of outcomes to distinguish the state pair under the conditions described
in the source protocol \cite{Yang2015}.

\subsection{LOCC checking and permutation}
The protocol distributes qudits in independently permuted sequences. The
permutations conceal which received subsystems belong to the same
multipartite state until the checking stage. Alice selects test positions,
announces the required local measurement bases, and receives the local
outcomes \cite{sutradhar2026pqa,rathore2026qkd,sutradhar2026cnn}. The product of the outcomes is compared with the expected
eigenvalue associated with the selected state and check operator. A
mismatch indicates disturbance and causes the session to abort. If the
checks pass, Alice reveals the positions of the unmeasured state instances
needed for secret recovery. The permutation and delayed disclosure are
important parts of the source protocol's eavesdropping-detection strategy
\cite{Yang2015}.

\subsection{Scope of this evaluation}
We retain the source protocol's access-structure motivation and checking
logic. We do not reproduce every stabilizer operator or claim a new
encoding. The numerical study abstracts each complete check into a
$d$-ary outcome that is either correct or erroneous. This abstraction
allows the finite-sample effect of noise and the number of checks to be
studied without making unsupported claims about a specific optical or
solid-state implementation.

\section{Channel and Check-Outcome Model}
\subsection{Independent replacement noise}
Assume each of the $n$ qudits participating in a tested multipartite state
passes through an independent channel
\begin{equation}
\mathcal{E}_{p}(\rho)=(1-p)\rho+p\frac{I_d}{d},
\label{eq:channel}
\end{equation}
where $p$ is the replacement probability per qudit. This is a simple
depolarizing-to-maximally-mixed model. It is not a complete description of
all laboratory noise, but it has a direct probabilistic interpretation.

For a correlation check involving all $n$ subsystems, the probability that
none of the qudits is replaced is $(1-p)^n$. Under the model, a check is
correct whenever the full correlation is preserved. If at least one
subsystem is replaced, the check outcome is modelled as uniformly distributed
over the $d$ possible values. The conditional probability of a mismatch is
therefore $(d-1)/d$. The resulting single-check error probability is
\begin{equation}
q_{\mathrm{ch}}(d,n,p)=
\frac{d-1}{d}\left[1-(1-p)^n\right].
\label{eq:qnoise}
\end{equation}
This expression is the defining assumption of the present abstraction.
It should not be interpreted as a universal formula for every physical
depolarizing channel or every stabilizer measurement.

\subsection{Finite number of checks}
Let $m$ be the number of independently selected check rounds. Alice aborts
if at least one check is inconsistent. Under independent check outcomes,
the probability of an honest session being aborted is
\begin{equation}
P_{\mathrm{FA}}(d,n,p,m)
=1-\left[1-q_{\mathrm{ch}}(d,n,p)\right]^m.
\label{eq:falseabort}
\end{equation}
Here, $P_{\mathrm{FA}}$ is the false-abort probability, not the probability
of a successful eavesdropping attack. The probability that an honest session
passes all checks is $1-P_{\mathrm{FA}}$.

\subsection{Simplified intercept--resend benchmark}
For a deliberately conservative and simplified benchmark, assume an
intercept--measure--resend action completely randomizes the tested
$d$-ary correlation outcome. A uniformly random outcome matches the
expected value with probability $1/d$. Thus,
\begin{equation}
q_{\mathrm{IR}}(d)=1-\frac{1}{d}=\frac{d-1}{d},
\label{eq:qir}
\end{equation}
and the probability that at least one of $m$ independent checks detects
the disturbance is
\begin{equation}
P_{\mathrm{D,IR}}(d,m)=1-\left(\frac{1}{d}\right)^m.
\label{eq:pdet}
\end{equation}
This benchmark is not a proof against optimal, coherent, or protocol-aware
attacks. In particular, it does not model an adversary's information gain,
ancilla interactions, partial interception, or adaptive strategies. It is
used only to quantify the finite-check response to a fully randomized
test outcome.

\section{Simulation Methodology}
\subsection{Parameter space}
The simulation evaluates prime dimensions $d\in\{3,5,7,11\}$ and sets
$n=d$, consistent with the $d$-qudit state family used in the source
construction. The per-qudit replacement probability is
$p\in\{0.001,0.005,0.01,0.02\}$, and the number of checks is
$m\in\{10,20,50,100\}$. Each reported Monte Carlo probability uses
$N_{\mathrm{MC}}=200\,000$ independent trials. A fixed pseudorandom seed
(20261207) makes the sampling reproducible.

\begin{table}[t]
\centering
\caption{Simulation parameters}
\label{tab:params}
\begin{tabular}{ll}
\toprule
Parameter & Values \\
\midrule
Prime dimension, $d$ & 3, 5, 7, 11 \\
Number of subsystems, $n$ & $n=d$ \\
Replacement probability, $p$ & 0.001, 0.005, 0.01, 0.02 \\
Number of checks, $m$ & 10, 20, 50, 100 \\
Monte Carlo trials & 200,000 per point \\
Pseudorandom seed & 20261207 \\
Attack benchmark & Uniformly randomized check outcome \\
\bottomrule
\end{tabular}
\end{table}

\subsection{Monte Carlo estimators}
For each parameter combination, the simulator samples the number of
erroneous check outcomes from a binomial distribution:
\begin{equation}
E_{\mathrm{ch}}\sim\operatorname{Binomial}
(N_{\mathrm{MC}},q_{\mathrm{ch}}).
\end{equation}
The estimated single-check error rate is
$\widehat q_{\mathrm{ch}}=E_{\mathrm{ch}}/N_{\mathrm{MC}}$.
For a block of $m$ checks, each trial samples $m$ independent outcomes
and records an abort if one or more checks fail. The estimated false-abort
probability is the fraction of trials that abort. The attack benchmark is
sampled in the same way using $q_{\mathrm{IR}}$.

For a Bernoulli estimate $\hat{P}$ based on $N_{\mathrm{MC}}$ trials, the
estimated standard error is
\begin{equation}
\operatorname{SE}(\hat P)=
\sqrt{\frac{\hat P(1-\hat P)}{N_{\mathrm{MC}}}}.
\label{eq:se}
\end{equation}
The analytic expressions in Eqs.~(\ref{eq:qnoise})--(\ref{eq:pdet})
are calculated independently and used as reference values. The simulator
does not generate quantum states or execute quantum gates; it samples the
classical check-outcome model defined above.

\section{Results}
\subsection{Single-check error under channel noise}
Equation~(\ref{eq:qnoise}) predicts that the single-check error probability
increases with both $p$ and the number of subsystems $n$. For a fixed
replacement probability, a larger multipartite state has more opportunities
for at least one subsystem to be affected. The factor $(d-1)/d$ accounts
for the chance that a randomized $d$-ary outcome differs from the expected
one.

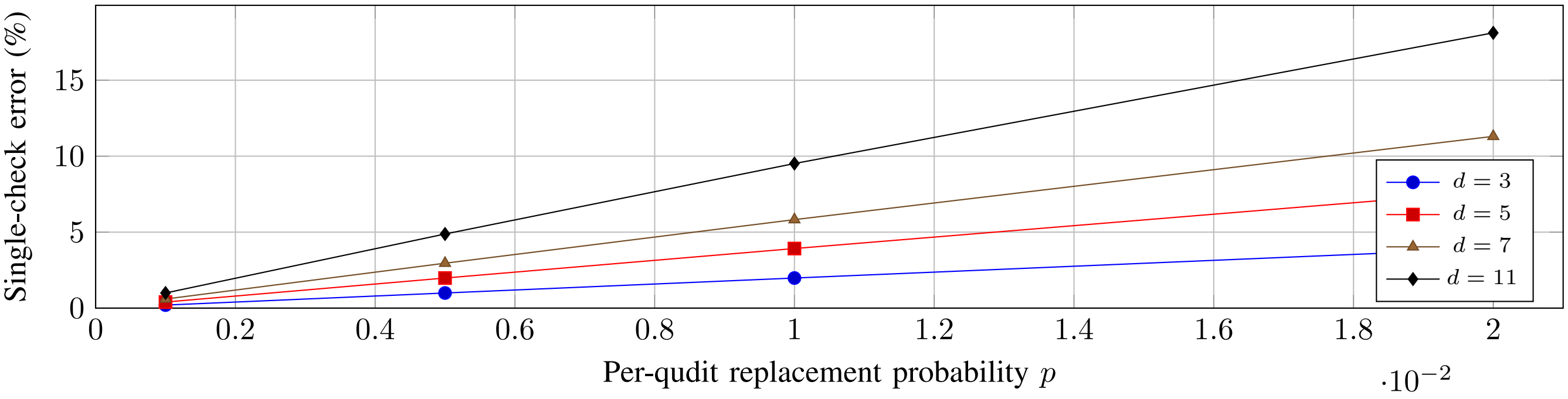
\begin{figure}[t]
\centering
\begin{tikzpicture}
\begin{axis}[width=\columnwidth,height=5.0cm,
xlabel={Per-qudit replacement probability $p$},
ylabel={Single-check error (\%)},
xmin=0,xmax=0.021,ymin=0,
legend style={font=\scriptsize,at={(0.98,0.02)},anchor=south east},
grid=major]
\addplot+[mark=*] coordinates {(0.001,0.1998) (0.005,0.9950) (0.010,1.9801) (0.020,3.9205)};
\addlegendentry{$d=3$}
\addplot+[mark=square*] coordinates {(0.001,0.3992) (0.005,1.9801) (0.010,3.9208) (0.020,7.6863)};
\addlegendentry{$d=5$}
\addplot+[mark=triangle*] coordinates {(0.001,0.5982) (0.005,2.9554) (0.010,5.8230) (0.020,11.3035)};
\addlegendentry{$d=7$}
\addplot+[mark=diamond*] coordinates {(0.001,0.9950) (0.005,4.8769) (0.010,9.5147) (0.020,18.1153)};
\addlegendentry{$d=11$}
\end{axis}
\end{tikzpicture}
\caption{Analytic single-check error probability versus per-qudit
replacement probability, with $n=d$.}
\label{fig:noise}
\end{figure}

The curve in Fig.~\ref{fig:noise} is generated directly from
Eq.~(\ref{eq:qnoise}). The Monte Carlo estimate of the single-check
error rate agrees with the analytic value within sampling uncertainty
for all tested settings. This agreement validates the implementation of
the stated stochastic model; it does not validate the model as a complete
physical description of an experimental device.

\subsection{False-abort probability}
Table~\ref{tab:falseabort} reports the analytic and simulated false-abort
probabilities for $p=0.01$ and $m=20$. The results show that even moderate
per-qudit noise can accumulate across a multipartite correlation check and
a finite sequence of checks. The probability of an honest abort is
therefore sensitive to both dimension and test count.

\begin{table}[t]
\centering
\caption{False-abort probability at $p=0.01$ and $m=20$}
\label{tab:falseabort}
\begin{tabular}{ccrrr}
\toprule
$d$ & $n$ & $q_{\mathrm{ch}}$ (\%) &
Analytic (\%) & Simulated (\%)\\
\midrule
3 & 3 & 1.980 & 32.967 & 32.827 \\
5 & 5 & 3.921 & 55.065 & 54.926 \\
7 & 7 & 5.823 & 69.877 & 70.049 \\
11 & 11 & 9.515 & 86.462 & 86.364 \\
\bottomrule
\end{tabular}
\end{table}

For example, with $d=n=3$, the analytic single-check error rate is
approximately 1.99\%, and twenty checks produce a false-abort probability
of approximately 33.1\%. For $d=n=11$, the single-check error rate is
higher because the tested correlation spans more subsystems. The increase
in false abort is a direct consequence of the assumed independent
replacement model and the abort-on-any-error rule.

\subsection{Detection probability of the benchmark attack}
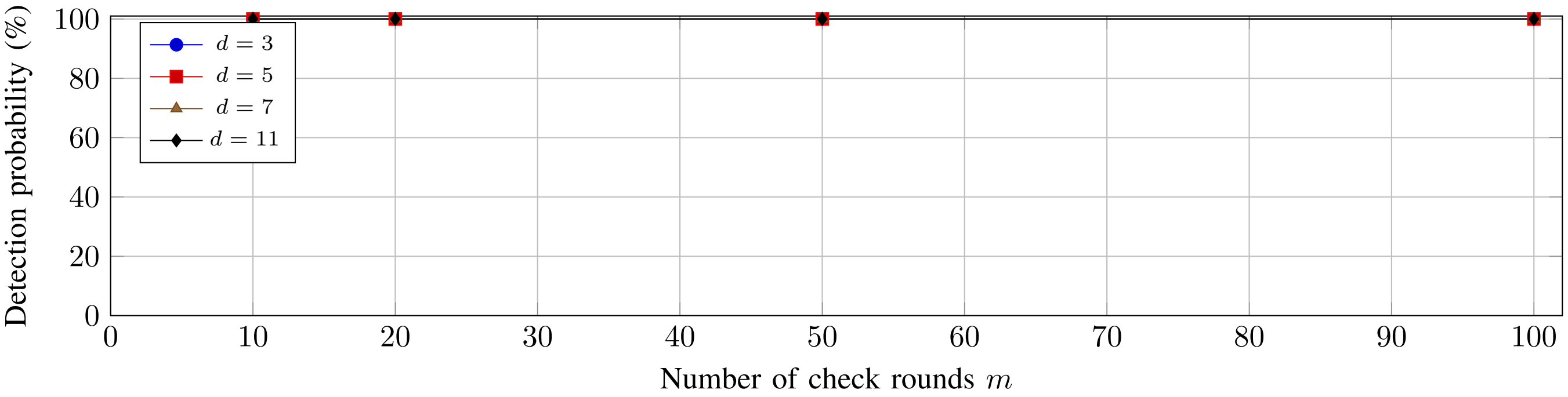
\begin{figure}[t]
\centering
\begin{tikzpicture}
\begin{axis}[width=\columnwidth,height=5.0cm,
xlabel={Number of check rounds $m$},
ylabel={Detection probability (\%)},
xmin=0,xmax=102,ymin=0,ymax=101,
legend style={font=\scriptsize,at={(0.02,0.98)},anchor=north west},
grid=major]
\addplot+[mark=*] coordinates {(10,99.998306) (20,100.000000) (50,100.000000) (100,100.000000)};
\addlegendentry{$d=3$}
\addplot+[mark=square*] coordinates {(10,99.999990) (20,100.000000) (50,100.000000) (100,100.000000)};
\addlegendentry{$d=5$}
\addplot+[mark=triangle*] coordinates {(10,100.000000) (20,100.000000) (50,100.000000) (100,100.000000)};
\addlegendentry{$d=7$}
\addplot+[mark=diamond*] coordinates {(10,100.000000) (20,100.000000) (50,100.000000) (100,100.000000)};
\addlegendentry{$d=11$}
\end{axis}
\end{tikzpicture}
\caption{Detection probability for the fully randomized check-outcome
benchmark.}
\label{fig:attack}
\end{figure}

Under the simplified intercept--resend benchmark, the probability of a
mismatch in one check is $(d-1)/d$. Equation~(\ref{eq:pdet}) therefore
predicts rapid growth in detection probability with the number of checks.
Figure~\ref{fig:attack} plots the analytic detection probability for the
tested dimensions.

The analytic and Monte Carlo attack-detection estimates are close. At
$m=20$, the probability of escaping all checks is $d^{-20}$ under this
benchmark, which is negligible for the tested dimensions. This high
detection probability must be interpreted narrowly: it applies to the
assumed full-randomization attack and cannot be generalized to arbitrary
quantum attacks.

\subsection{Joint effect of check count and channel noise}
Increasing $m$ improves the benchmark attack-detection probability but
also increases the honest false-abort probability. This is the central
operational trade-off. A system designer should not select $m$ using
attack detection alone. Instead, the acceptable false-abort rate and
the expected channel quality should be specified first.

For a target false-abort probability $\alpha$, Eq.~(\ref{eq:falseabort})
implies
\begin{equation}
m\leq
\frac{\ln(1-\alpha)}
{\ln(1-q_{\mathrm{ch}})}.
\label{eq:mmax}
\end{equation}
For a target benchmark detection probability $\beta$, Eq.~(\ref{eq:pdet})
implies
\begin{equation}
m\geq
\frac{\ln(1-\beta)}{\ln(1/d)}.
\label{eq:mmin}
\end{equation}
A feasible check count exists only if the lower bound from
Eq.~(\ref{eq:mmin}) does not exceed the upper bound from
Eq.~(\ref{eq:mmax}). These expressions give a simple screening rule
under the stated assumptions. They are not a security parameter selection
rule for a real deployment.

\section{Discussion}
\subsection{Interpretation of the results}
The simulations support three conclusions within the adopted model.
First, channel disturbance accumulates with the number of subsystems
participating in a correlation check. Second, repeated checks amplify
the probability of detecting a fully randomized outcome. Third, the
same repeated-check strategy amplifies the probability of aborting an
honest noisy session. These conclusions follow from the independent
Bernoulli assumptions and should be re-evaluated when correlated noise
or adaptive adversaries are considered. The source paper also emphasizes that threshold access structure and
information leakage are distinct issues. In particular, it analyzes
ramp behavior in existing LOCC-QSS schemes and quantifies the information
available to coalitions below the nominal threshold in a specific
$(5,6)$ example. The present simulation does not reproduce that
minimum-error quantum-state-discrimination analysis. It focuses on
channel-induced check errors and finite-check detection. Therefore,
the numerical results must not be interpreted as a new proof of perfect
secrecy or as a numerical estimate of coalition information leakage.

\subsection{Comparison with the source protocol}
The source protocol uses randomized ordering of the transmitted qudits,
selected test positions, local measurements, and comparison of products
of measurement outcomes with expected eigenvalues. The present model
retains the abstract check-and-abort structure while replacing the
underlying quantum measurement process with a $d$-ary stochastic
outcome model. This abstraction makes finite-sample behavior easy to
analyze, but it omits the detailed operator structure and the dependence
between measurement outcomes that may arise in a physical implementation.

\subsection{Practical implications}
For an implementation study, the channel parameter $p$ should be estimated
from calibration data rather than assumed. The check count should then
be selected by jointly considering the target detection probability,
the tolerated false-abort rate, and the cost of consuming test states.
A deployment should also distinguish loss events from wrong outcomes,
since photon loss, detector dark counts, basis misalignment, and
multi-photon emissions do not generally behave as maximally mixed
replacement noise.

\section{Limitations and Future Work}
This study has several limitations.
\begin{itemize}
\item \textbf{Outcome-level abstraction:} the simulator samples check
      outcomes and does not construct density matrices or execute quantum
      circuits.
\item \textbf{Independent noise:} each qudit and each check is assumed
      independent. Correlated drift and collective channel effects are
      not included.
\item \textbf{Simplified adversary:} the intercept--resend benchmark
      randomizes the check outcome completely. It does not represent
      optimal individual attacks, coherent attacks, dishonest coalitions,
      or ancilla-assisted strategies.
\item \textbf{No leakage calculation:} the paper does not calculate
      accessible information, Holevo information, or minimum-error
      discrimination probabilities for unauthorized coalitions.
\item \textbf{No hardware model:} source imperfections, detector
      efficiency, dark counts, basis-dependent errors, and finite-key
      effects are omitted.
\end{itemize}

Future work should implement the exact generalized Pauli measurements
and multipartite states in a density-matrix simulator. A second stage
should add realistic loss and detector models, then compare independent
and correlated attacks. A rigorous security analysis should quantify
the information available to unauthorized coalitions and derive a
composable finite-size security statement. Finally, experimental
parameters from a photonic or trapped-ion platform could be used to
replace the abstract channel parameter with calibrated physical
quantities.

\section{Conclusion}
This paper presented a reproducible finite-check simulation study for
the standard $(2,n)$ LOCC-QSS setting based on multipartite qudit
correlations. Under an explicitly defined independent replacement
channel, the single-check error probability is given by
Eq.~(\ref{eq:qnoise}), and the probability of an honest abort after
$m$ checks is given by Eq.~(\ref{eq:falseabort}). A simplified
intercept--resend benchmark yields the detection probability in
Eq.~(\ref{eq:pdet}). Monte Carlo experiments with 200,000 trials per
parameter point agree with these analytic expressions. The results
demonstrate the trade-off between stronger checking and increased
false alarms under noise. The study is a simulation-based extension
and baseline evaluation of the published LOCC-QSS setting; it does
not introduce a new QSS protocol or establish security against general
quantum adversaries.

\end{document}